\documentclass[prc,aps,nofootinbib,showkeys,showpacs,twocolumn]{revtex4-2}
\usepackage{epsfig}
\usepackage{graphicx}
\usepackage{amssymb}
\usepackage{float} 
\usepackage{booktabs}
\usepackage{color}
\usepackage{upgreek}
\usepackage{mathtools}
\usepackage{bm}
\usepackage{comment}
\usepackage{tikz}
\usepackage{braket}
\usepackage{quantikz}
\definecolor{pscolor}{RGB}{232,231,248}
\definecolor{bscolor}{RGB}{255,240,222}
\definecolor{Kerrcolor}{RGB}{221,239,229}
\definecolor{Pcolor}{RGB}{230,226,247}
\usepackage{tcolorbox}

\begin{document}

\title{
Lipkin model described on photonic quantum computers using dual-rail, $d$-rail or qumode programming}

\author{Samira Baid} \email{samira.baid@cea.fr}
\affiliation{Universit\'e Paris-Saclay, CEA, IRFU, 91191 Gif-sur-Yvette, France}
\affiliation{Universidad de Sevilla,  Dept. FAMN, Apartado 1065, E-41080 Sevilla, Spain}

\author{Denis Lacroix} \email{lacroix@ijclab.in2p3.fr}
\affiliation{Universit\'e Paris-Saclay, CNRS/IN2P3, IJCLab, 91405 Orsay, France}

\date{\today}
\begin{abstract}
The description of the Lipkin model with quantum computers based on photonic technology is discussed. Photons provide different 
ways to encode the problem, either using discrete variable (dual-rail or, more generally, $d$-rail) or continuous (qumode) variable programming. We show how the Lipkin model can be treated using these three encoding techniques to perform 
both non-equilibrium and equilibrium problems.  Discussions are made on possible applications on current and future experimental photonic quantum processor units.   
\end{abstract}


\maketitle

\section{Introduction}

Quantum computers based on photonic platforms are progressing rapidly, which makes this technology a serious candidate for future quantum programming (see reviews \cite{Kok2007,Obrien2007, Obrien2009,Weedbrook2012,Flamini2019,Slussarenko2019,Wang2020,Romero2025,Couteau2025,AspuruGuzik2012}). It was proved that photonic devices can be considered as universal and scalable quantum computers following the protocol proposed in Ref. \cite{Knill2001}. Programming with photons is rather specific and offers the possibility of using two different options, called continuous (CV) and discrete (DV) variable programming, respectively. In the 
DV programming, the quantum information is encoded in a finite-dimensional Hilbert space, equivalent to programming qubits or qudits. The CV programming is 
based on the notion of bosonic modes (qumodes) associated with a 
continuous, and a priori infinite Hilbert space. After the early application of the variational quantum eigensolver (VQE) using photons of Ref. \cite{Peruzzo2014}, a number of proof-of-principle applications have been made especially in quantum chemistry \cite{Sparrow2018,Yalouz2021,Zhu2024,Maring2024,Kim2024,Chiari2025,Knapik2025}, while only isolated applications have been proposed in condensed matter \cite{Xue2017}, and nuclear physics \cite{Lu2019}. Linear optics has also been used to prepare eigenstates of a two-spin anisotropic XY  Hamiltonian in a transverse field \cite{Barz2015}. The use of qumode naturally allows us to treat 
bosonic problems such as molecular vibrations, while fermionic 
problems usually require a discretized description. In recent years, special attention has been paid to the use of the hybrid qubit-qumode technique, which provides a natural environment for treating the coexistence of fermionic and bosonic degrees of freedom \cite{Chiari2025,Than2026,Crane2026,Ale2026,Delafosse2026}.   

As far as we know, the possibility of using photonic devices for low-energy nuclear physics problems has only been evoked in Ref. \cite{Lu2019}. A primary objective of the present work is to systematically investigate the use of different programming methods (dual rail, $d$-rail, and qumode) for a problem relevant 
to this field. A second objective is to clearly identify the advantages and disadvantages of each programming method, as well as challenges for future applications. The Lipkin-Meshkov-Glick (LMG) \cite{Lipkin65,Meshkov65,Glick65} appears as a natural testbench because (i) it can be considered as a simplified model for nucleons in a single $j$-shell, (ii)  it has regularly been used for quantum simulations both to test quantum algorithms or to perform experimental simulations \cite{Cervia21,Robbins21a,Romero22,Hlatshwayo22,Hlatshwayo23,Grossi2023,BeaujeaultTaudiere2024,Zheng2025,Chinnarasu2025,Hobday2025,Champion2025,Bao2026}, and (iii) this model can equivalently be interpreted as an interacting bosons or fermions problem.
Optical approaches to LMG related physics have been considered in cavity-mediated collective-spin systems and in classical nonlinear optics \cite{Morrison2008,Kam2026}. The two-spin anisotropic XY Hamiltonian studied experimentally using linear optics in Ref. \cite{Barz2015} contains the LMG Hamiltonian for
two spins ($N=2$) as a special case. Here, we investigate how the LMG model for general $N$ can be encoded in dual-rail, $d$-rail, and two-qumode photonic architectures for real-time evolution and ground-state preparation.

We begin below with a short introduction to the Lipkin model, with a special focus on the different ways it can be interpreted. As we will see, this multifaceted aspect of the model is particularly interesting for comparing the different simulation techniques that can be implemented on photonic devices. We then investigate 
its description using different approaches: the dual-rail, the qumode, and finally the $d$-rail encoding. In each case, we  underline the advantages and the main challenges. We finally  compare the techniques and their attractive aspects for
applying them to physical problems. 

\section{The LMG model and its different interpretations}

The LMG model is largely documented as well as its usefulness 
as a model to study quantum phase-transitions, or to test theoretical approaches. Recently, it also has been 
promoted as a benchmark for quantum simulations especially relevant for nuclear and neutrino physics \cite{Cervia21,Robbins21a,Romero22,Hlatshwayo22,Hlatshwayo23,Grossi2023,BeaujeaultTaudiere2024,Zheng2025,Chinnarasu2025,Hobday2025,Champion2025,Bao2026}. Here, we briefly underline the different interpretations of this model. 
\paragraph{\it LMG model as interacting spins:} The interpretation of the LMG model in terms of a spin system is certainly the simplest one to understand its symmetry and its classical simulability. Specifically, we consider a set of spins labeled by $i=1, \cdots, N$. Each spin is associated to the Pauli matrices $(X_i, Y_i, Z_i)$ and we denote by $(S_x, S_y, S_z)$ the total spin, with for instance $S_{x} = \frac{1}{2} \sum_i X_i$. We then write the LMG Hamiltonian as:
\begin{eqnarray}
    \frac{H_{\rm spin}}{\varepsilon} &=& - S_z - \frac{\chi}{(N-1)} \left( S^2_x - S^2_y \right) \label{eq:Hspin} \\
    &=& - \frac12\sum_{i=1}^{N}Z_i -\frac{\chi}{2(N-1)}\sum_{i<j}(X_iX_j-Y_iY_j).
    \label{eq:HPauli}
\end{eqnarray}
The quadratic term $S_x^2-S_y^2$ has the form of a two-axis countertwisting interaction \cite{Kitagawa1993}.
The specific normalization factor appearing in the right-hand-side term ensures that the quantum phase transition associated with parity symmetry-breaking occurs at $\chi=1$ in the thermodynamic limit. $\varepsilon$ is the energy difference 
between the two levels of the spins. Here, we directly normalize the Hamiltonian with it so that the energy and time will be shown in $\varepsilon$ and $\varepsilon^{-1}$ units
respectively. 

Using standard spin properties, it is easy to see that this Hamiltonian preserves total spin ${\bf S}^2$ and can be diagonalized by blocks in the basis $| S, M_z \rangle $ such that (assuming $\hbar=1$)
\begin{eqnarray}
{\bf S}^2 | S, M_z \rangle &=& S(S+1) | S, M_z \rangle, \nonumber \\
S_z | S, M_z \rangle &=& M_z | S, M_z \rangle. 
\end{eqnarray}
For $N$ spins and assuming invariance with respect to spin permutations, we have $S= N/2$. 
This Hamiltonian further preserves the parity. Then the total spin space is further split into the even and odd parity sub-blocks associated with even and odd values of $N/2-M_z$, respectively.   

\paragraph{\it LMG model as interacting fermions:} The LMG model was originally introduced to describe a set of interacting fermions occupying distinct equivalent two-level systems, where each fermion has access to one of two levels only. Assuming $N$ fermions, and labeling the lower (resp. upper) single-particle state by $0$ (resp. by $1$), the fermionic Hamiltonian is obtained from Eq. (\ref{eq:HPauli}) provided that we map the spin operators to Fock space operators such that:
\begin{eqnarray}
    S_z &=& \frac{1}{2} \sum_{\alpha} (f^\dagger_{\alpha,0} f_{\alpha,0} 
    - f^\dagger_{\alpha,1} f_{\alpha,1} ) , \nonumber \\
    S_+ &=& \sum_{\alpha}  f^\dagger_{\alpha,0} f_{\alpha,1},  \quad S_- = \sum_{\alpha}  f^\dagger_{\alpha,1} f_{\alpha,0}.   
\end{eqnarray}
Here $\{ f^\dagger_{\alpha,0}, f^\dagger_{\alpha,1}\}$ are the creation operators associated with the lower and upper levels of the two-level $\alpha$. In the fermionic case, the total spin symmetry is identified with the permutation invariance of the fermions.  

\paragraph{\it LMG model as interacting bosons:} This model can finally be interpreted as two interacting bosons, for instance using the Schwinger boson mapping of spins.
Denoting by $(a^\dagger_0, a^\dagger_1)$ the creation of the bosons $0$ and $1$, the bosonic Hamiltonian can be again obtained from Eq. (\ref{eq:Hspin}), provided that:
\begin{eqnarray}
\begin{array}{l}
   \displaystyle S_z = \frac{1}{2}\left(a^\dagger_0 a_0 - a^\dagger_1 a_1\right),  \\
    \\
    S_+ = S_x + i S_y = a^\dagger_0 a_1 , \qquad  S_- = S_x - i S_y = a^\dagger_1 a_0.  
\end{array}
\label{eq:spin2qumode}
\end{eqnarray}
Together with $S_{x} = (S_+ + S_-)/2$ and $S_y = (S_+-S_-)/2i$,
then, the bosonic Hamiltonian reads: 
\begin{eqnarray}
\frac{H_B}{\varepsilon} &=& \frac{1}{2}\left(a^\dagger_1 a_1-a^\dagger_0 a_0\right) \nonumber \\
&-&\frac{\chi}{2(N-1)}\left[\left(a^\dagger_1a_0\right)^2+\left(a^\dagger_0a_1\right)^2\right]. \label{eq:Hboson}
\end{eqnarray}
The creation/annihilation operators obey standard bosonic rules and, denoting 
by $| n \rangle$ the number of quanta in a given boson, one has, for instance:
\begin{eqnarray}
\hat a_i\ket{n}=\sqrt{n}\ket{n-1},
 \qquad
 \hat a^\dagger_i\ket{n}=\sqrt{n+1}\ket{n+1},
  i=0,1.
\end{eqnarray}
A complete basis of the problem is given by $| n_1, n_0 \rangle$ where $n_0$ (resp. $n_1$) refers to the number of bosons in $0$ (resp. in $1$). The Hamiltonian (\ref{eq:Hboson}) preserves the total number of bosons. If we consider $N$ bosons in total, we can restrict the solution to the states $\{ |n,N-n\rangle \}_{n=0,\ldots,N}$ with $n$ the number of bosons in $1$. These states are the strict equivalent to the $| S, M_z \rangle$  states with the identification $S= N/2$, and $M_z = N/2-n$.

\section{Quantum simulation of the LMG model on photonic platforms}

The advantage of having different interpretations of the LMG model lies in the possibility of picking one of them that appears more suitable for quantum simulations. Below, we consider both discrete- and continuous-variable programming. 

\subsection{Selected aspects of quantum computing with photons: qumodes, $d$-rail and dual-rail}
\label{sec:quantumoptic}

We briefly recall here some basic aspects of photonic simulations that are useful to understand the discussion below (see refs. \cite{Weedbrook2012,Braunstein2005,Couteau2025,Romero2025}). We consider the situation where a given photon can be distributed coherently between a set of $d$ optical modes as:
\begin{equation}
    |n_{d-1}, \cdots , n_1,n_0 \rangle,
\end{equation}
where $n_i$ denotes the number of photons occupying optical mode $i$. These modes are associated with the bosonic operators 
$\{a^\dagger_i\}_{i=0, \cdots,d-1}$. 

Some specific native operations can be performed on the modes in optical platforms. Among them, one can mention those allowing the linear transformations $a_i^\dagger \longrightarrow \sum_{j=0}^{d-1} U_{ji} a_j^\dagger$, where $U$ is a $d \times d$ unitary matrix. It could 
be shown that any unitary transformation can be decomposed in terms 
of Phase-Shifter (PS)  and Beam-Splitter (BS) that act respectively on one and two modes \cite{Reck1994,Clements2016}. Such operations are given by:
\begin{eqnarray}
PS_j(\varphi)&=& \exp\bigl(i\varphi a_j^\dagger a_j\bigr),
\label{eq:PS}\\
BS_{ij}(\theta) &=& \exp\!\left[\theta\left(a_j^\dagger a_i-a_i^\dagger a_j\right)\right]. \label{eq:BS}
\end{eqnarray}
These elementary operations preserve the number of modes $N= \sum_i n_i$. They are also deterministic, i.e., provided that the experimental 
photonic device is perfect, they are realized with probability equal to 
$1$. As we will discuss later, some operations can only be realized with some chance of success, in which case we will call them "probabilistic". Besides the PS and BS operations, there are other 
possible elementary operations that could be applied to the modes, such as displacements, squeezing, ... but that do not necessarily conserve the mode number. Such operations will be introduced below when necessary. 

A standard technique to encode qubits, or more generally qudits, is to use the $d$-rail programming that restricts the system to a single photon distributed across $d$ optical modes. Then a "Logical" (L) qudit is built up from the correspondence \cite{Romero2025}:
\begin{eqnarray}
    | 0,0,  \cdots, 0, 1 \rangle &\longrightarrow& |0 \rangle_L ,
    \nonumber \\
    | 0,0, \cdots, 1, 0 \rangle  &\longrightarrow& |1 \rangle_L ,
    \nonumber \\
    &\cdots&  \nonumber \\
    | 1,0, \cdots, 0, 0 \rangle  &\longrightarrow& |d-1 \rangle_L .  
\end{eqnarray}
Here, the state on the left-hand side denotes the mode occupations.
Notably, the manipulations of modes/qumodes are the native operations 
that can be made on devices. In a $d$-rail approach, these operations result in manipulating logical qudits. For instance, we have for the phase-shifter
and beam-splitter:
\begin{equation}
 PS_j(\varphi)\ket{k}_{\mathrm L}
 =\begin{cases} e^{i\varphi}\ket{k}_{\mathrm L},& k=j,\\
                   \ket{k}_{\mathrm L},&k\neq j,
   \end{cases}
\end{equation}
and 
\begin{eqnarray}
 BS_{ij}(\theta)\ket{i}_{\mathrm L}
 &=&\cos\theta\ket{i}_{\mathrm L}+\sin\theta\ket{j}_{\mathrm L}, \nonumber \\
 BS_{ij}(\theta)\ket{j}_{\mathrm L}
 &=&-\sin\theta\ket{i}_{\mathrm L}+\cos\theta\ket{j}_{\mathrm L}. 
 \label{eq:bs-action}
\end{eqnarray}
Dual-rail programming is a specific case where two optical modes are used for each photon, enabling qubit manipulation. 
In this case, we simply end up with the correspondence:
\begin{eqnarray}
    |0\rangle_L &\longleftrightarrow& |0,1\rangle, \quad 
    |1\rangle_L \longleftrightarrow |1,0\rangle. 
\end{eqnarray}
Working with dual-rail is equivalent to performing digital quantum 
computing using qubits and consists in manipulating states in a discretized and truncated Hilbert space, hence the name DV programming. The $d$-rail extends 
this programming to qudits and is also a DV programming. Manipulating directly optical modes (qumodes) leads to a continuous, non-truncated 
programming and is the starting point of the CV approach. 
\begin{figure*}[htbp]
    \centering
\begin{quantikz}[row sep=0.85cm, column sep=0.13cm]
\lstick{$\ket{0}_{\rm L}$} & \qw & \qw & \qw & \gate[style={fill=pscolor}]{\mathrm{PS}_0\!\left(-\frac{\pi}{2}\right)} & \gate[2,style={fill=bscolor}]{\mathrm{BS}_{01}(\theta_0)} & \gate[style={fill=pscolor}]{\mathrm{PS}_0\!\left(+\frac{\pi}{2}\right)} & \gate[style={fill=pscolor}]{\mathrm{PS}_0(\varphi_0)} & \qw \\
\lstick{$\ket{1}_{\rm L}$} & \gate[style={fill=pscolor}]{\mathrm{PS}_1\!\left(-\frac{\pi}{2}\right)} & \gate[2,style={fill=bscolor}]{\mathrm{BS}_{12}(\theta_1)} & \gate[style={fill=pscolor}]{\mathrm{PS}_1\!\left(+\frac{\pi}{2}\right)} & \qw & \qw & \qw & \gate[style={fill=pscolor}]{\mathrm{PS}_1(\varphi_1)} & \qw \\
\lstick{$\ket{2}_{\rm L}$} & \qw & \qw & \qw & \qw & \qw & \qw & \gate[style={fill=pscolor}]{\mathrm{PS}_2(\varphi_2)} & \qw
\end{quantikz}
    \caption{Illustration of the Trotter-Suzuki evolution for the LMG model 
    using the $d$-rail encoding for the case $M=2$.}
    \label{fig:drail-onetimestep}
\end{figure*}
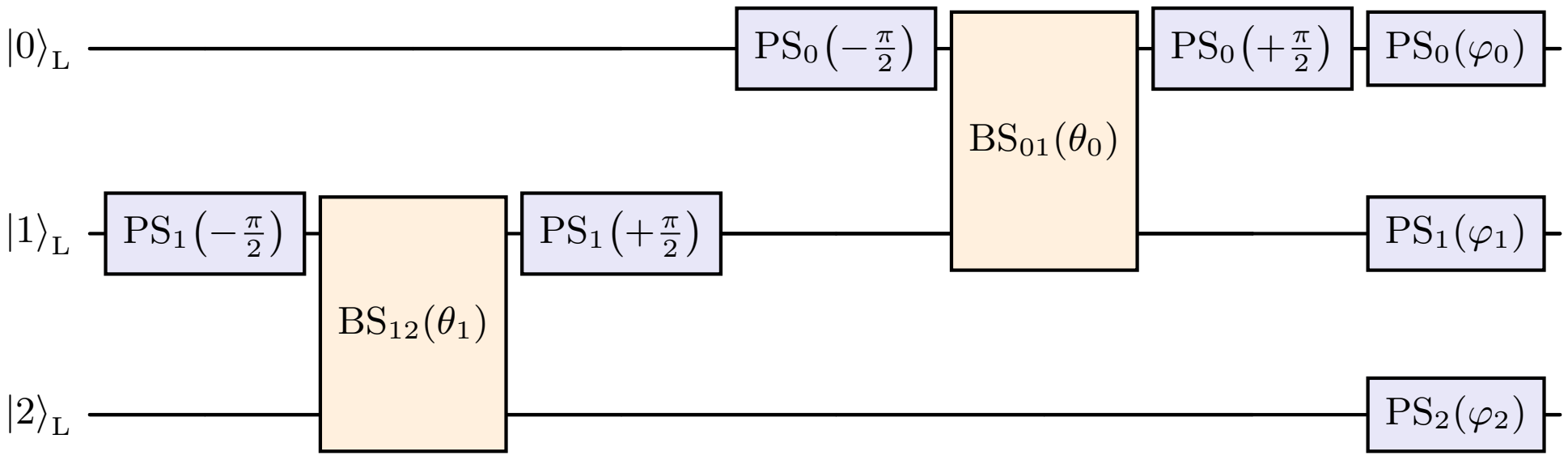

\subsection{LMG model with $d$-rail approach}
\label{sec:drail}

The most direct approach to simulate the LMG model on a photonic 
device is to consider the $d$-rail encoding. Notably, the technique we discuss here was also used in Ref. \cite{Lu2019} to illustrate prototype applications in nuclear systems using photons, demonstrating, at the same time, the experimental feasibility. 

We consider here the simulation of a system described in a given block 
of total spin. Then, a convenient basis for treating the problem is 
formed by the $\{| S=N/2, S_z \rangle\}$ states. The set of states 
can be directly associated with a single qudit  with $d = 2S+1 = N+1$ using the prescription 
\begin{eqnarray}
    | S, S_z = N/2-k  \rangle & \longrightarrow & | k \rangle_L, \quad k=0, \cdots , N .  \label{eq:Squbit}
\end{eqnarray}
The corresponding Hamiltonian in terms of qumode operators is given in 
Appendix \ref{app:Hdrail}. A further reduction of the number of qumodes 
can be made if one also uses parity conservation. 
Let us assume that $N$ is even, with $N=2M$.
Introducing $k=N/2-S_z$, one can separate the states
having even or odd values of $k$ and associate a
single qudit to each parity block. This gives the prescription for the qudit:
\begin{eqnarray}
     | S, S_z = M-2m  \rangle & \rightarrow & | m \rangle_L, \quad m=0, \cdots , M  \label{eq:Squditeven}
\end{eqnarray}
and 
\begin{eqnarray}
     | S, S_z = M -2m-1 \rangle  \rightarrow  | m \rangle_L, \quad m=0, \cdots , M-1 \label{eq:Squditodd}
\end{eqnarray}
respectively to treat even or odd parity systems. The corresponding 
qumode Hamiltonians are given in Eqs. (\ref{eq:hk-even}) and (\ref{eq:hk-odd}). 

\subsubsection{System evolution in $d$-rail programming}

Our first objective is to perform the evolution of the system, given an initial state $\ket{\Psi(t=0)}$ that belongs to the even parity sector. According to the discussion above, in a $d$-rail approach, its preparation and evolution can be described with a single qudit distributed on $d=M+1$ modes. As shown in Appendix \ref{app:Hdrail}, the bosonic Hamiltonian corresponding to the LMG model then reads:
\begin{eqnarray}
    H_{\rm e} = \sum_{m=0}^{M} \varepsilon^{\rm e}_m a_m^\dagger a_m +
    \sum_{m=0}^{M-1} h_{2m}  \left(a_{m+1}^\dagger a_m
    +a_m^\dagger a_{m+1}\right). \label{eq:hk-emain} 
\end{eqnarray}
The evolution can be performed using the first-order 
Trotter--Suzuki decomposition to approximate the exact 
propagator. Specifically, for a time step $\Delta t$, 
we use
\begin{eqnarray}
    U(\Delta t) &=& e^{-i \Delta t H_{\rm e}} ,\nonumber \\
    &\simeq& \prod_{m=0}^{M}
    e^{-i \Delta t \varepsilon^{\rm e}_m 
    a^\dagger_m a_m} \nonumber \\
    &\times& \prod_{m=0}^{M-1}
    e^{-i \Delta t h_{2m}
    \left(a_{m+1}^\dagger a_m 
    +a_m^\dagger a_{m+1}\right)} \nonumber \\
    &\equiv& \left(\prod_{m=0}^{M} 
    U^1_m(\Delta t)\right)
    \left(\prod_{m=0}^{M-1} 
    U^2_m(\Delta t)\right).
    \label{eq:trotter}
\end{eqnarray}
Each term acting on a single mode can be directly 
implemented as a PS operation on this mode, as given 
by Eq.~(\ref{eq:PS}), with the phase 
$\varphi_m = -\Delta t \varepsilon^{\rm e}_m$.

To implement the term acting on the two modes 
$(m,m+1)$, one can use the identity
\begin{eqnarray}
    && PS_i\left(\frac{\pi}{2}\right)
    \left(a_j^\dagger a_i-a_i^\dagger a_j\right)
    PS_i\left(-\frac{\pi}{2}\right) \nonumber \\
    && \qquad =
    -i\left(a_i^\dagger a_j+a_j^\dagger a_i\right),
\end{eqnarray}
from which we deduce the correspondence
\begin{eqnarray}
    e^{-i \theta (a^\dagger_i a_j 
    + a^\dagger_j a_i)}
    &=&
    PS_i\left(\frac{\pi}{2}\right)
    BS_{ij}(\theta)
    PS_i\left(-\frac{\pi}{2}\right).
    \label{eq:BS_hopping}
\end{eqnarray}
Accordingly, the term $U^2_m(\Delta t)$ can be 
implemented by setting $(i,j)=(m,m+1)$ and
$\theta=\theta_m=\Delta t h_{2m}$. The circuit implementing one Trotter step is shown in Fig. \ref{fig:drail-onetimestep}.

\subsubsection{Measuring observables}

A wave-function in the $d$-rail register can be decomposed as:
\begin{eqnarray}
    \ket{\Psi(t)}=\sum_{m=0}^{M}c_m\ket{m}_{\rm L}. \label{eq:state-drail}
\end{eqnarray}
The probability $p_m = |c_m|^2$ can be obtained from the 
measurement of the photon counting in each mode. We have 
in particular $p_m (t) = \langle a^\dagger_m a_m \rangle$. Observables that are diagonal in the computational basis can directly be obtained from the probabilities. We have, for instance: 
\begin{eqnarray}
    \langle S_z (t) \rangle &=& -\sum_m \varepsilon^{\rm e}_m p_m, \quad  \langle S^2_z (t) \rangle = \sum_m \left[ \varepsilon^{\rm e}_m \right]^2 p_m, \cdots 
\end{eqnarray}
$S_{x,y}$ do not preserve parity, and therefore by construction $\langle S_x (t) \rangle = \langle S_y (t) \rangle =0$ at all time. In contrast, $S^2_x$ and $S^2_y$, which are required to compute the energy (see Eq. (\ref{eq:Hspin})), preserve parity and evolve in time. Below, we focus directly on energy estimation, which will be useful later for implementing variational optimization techniques.  Given the state (\ref{eq:state-drail}), the (even sector) Hamiltonian is given by:
\begin{equation}
\langle H_{\rm e}(t) \rangle =
\sum_{m=0}^{M}\varepsilon_m^{\rm e} p_m
+2\sum_{m=0}^{M-1}h_{2m} {\rm Re}(c_m^*c_{m+1}).
\label{eq:energy-even}
\end{equation}
As discussed above, $p_m$ can be directly obtained in the $\{\ket{m}_L\}$
basis. For the second part, we can follow the standard strategy consisting in 
rotating the computational basis before measuring the system. Specifically, a $BS_{m,m+1}(-\pi/4)$ should 
be performed prior to the measurement. Denoting by $|m'\rangle_L$ and 
$|m'+1 \rangle_L$ the rotated states, it can then be shown that
\begin{eqnarray}
    p'_m-p'_{m+1}&=& 2\,{\rm Re}\left(c_m^*c_{m+1}\right).
\end{eqnarray}

This shows that we can get the second term appearing in the Hamiltonian simply by performing $BS(-\pi/4)$ prior to the measurement and then subtracting the probabilities obtained by measurement 2-by-2. Noteworthy, we should normally do independent 2-by-2 rotations to get each ${\rm Re} \left( c^*_m c_{m+1} \right)$, but these rotations are not independent because they can share the same index. One might reduce the number of circuits to perform, using only two circuits where we perform parallel rotations of disconnected pairs, for instance, one circuit for $(0,1) , (2,3), (4,5) , \cdots$, that gives us half of the expectation values, and another circuit for $(1,2), (3,4), ...$ for the other half. Estimation of $\langle S^2_x\rangle$ or $\langle S^2_y\rangle$ can be made using the same technique.

\subsubsection{Results using $d$-rail encoding}

\begin{figure}
    \centering
   \includegraphics[width=\columnwidth]{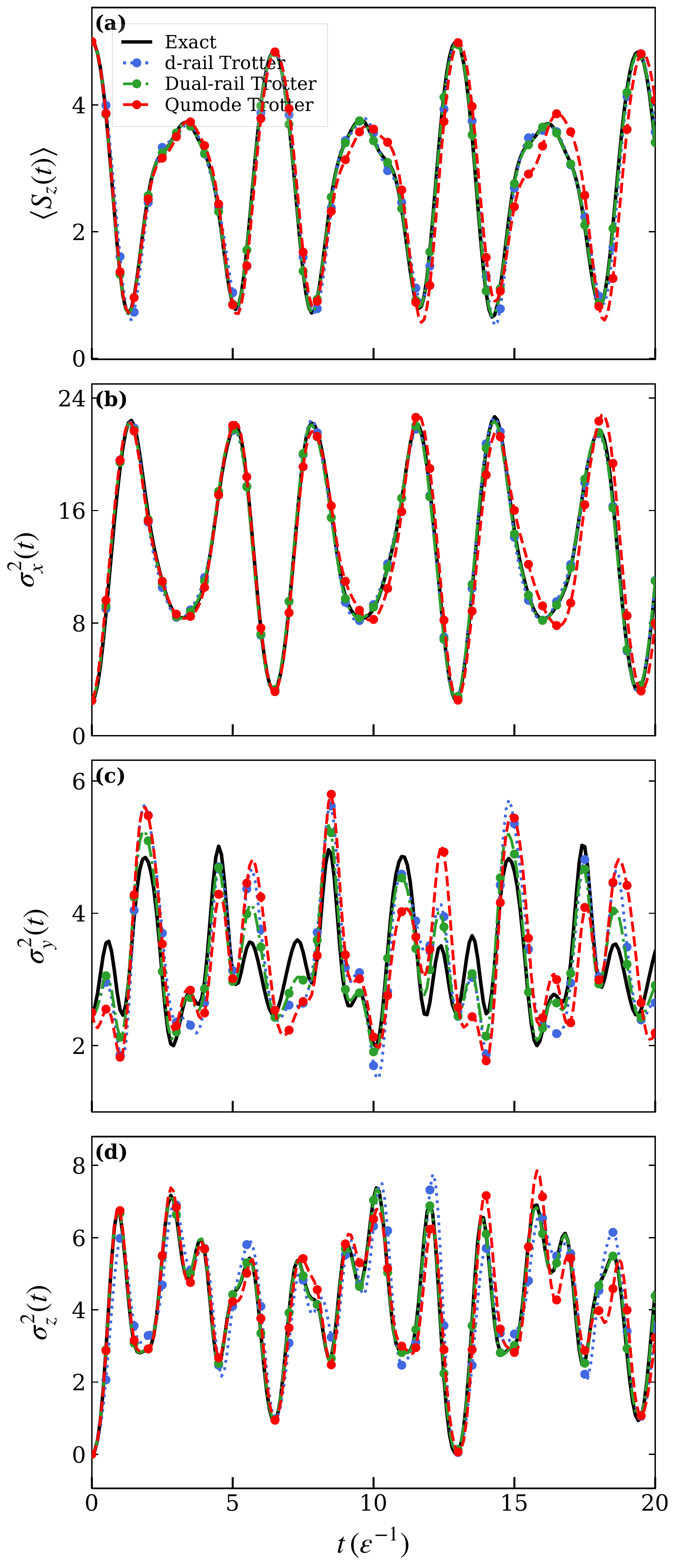}
   \caption{Exact evolution (black solid line) of (a) $\langle S_z\rangle$, (b) 
   $\sigma^2_{x}(t)$, (c) $\sigma^2_{y}(t)$, and (d) $\sigma^2_{z}(t)$ displayed as a function of time for $N=10$ and $\chi=2$. In each panel, the evolutions obtained using the $d$-rail (blue dotted line), dual-rail (green dot-dashed line), and qumode (red dashed line) programming are systematically shown. In all cases, the same Trotter-Suzuki time-step $\Delta t = 0.1 \varepsilon^{-1}$ is used.}
    \label{fig:meanfluc-all}
\end{figure}

We show in Fig. \ref{fig:meanfluc-all} the evolution of selected one-body and two-body observables obtained with the $d$-rail programming and compare them to the exact solution assuming that the initial state is $| 0 \rangle_L$.
This corresponds to the case $S_z = +S$, i.e. all particles have a spin up initially.  
In this figure, we directly show the quantum fluctuations of observables defined as:
\begin{eqnarray}
    \sigma^2_o &=& \langle O^2 \rangle  - \langle O \rangle^2. 
\end{eqnarray}
Results have been obtained by emulating the photonic device, using the standard Python language, on a classical computer using the Trotter-Suzuki method with the circuit of Fig. \ref{fig:drail-onetimestep} (generalized to $N=10$), and a time-step $\Delta t= 0.1 \varepsilon^{-1}$. 
The expectation values of different observables are directly computed from the evolved wave function and not from measurements. So the only source of errors in Fig. 
\ref{fig:meanfluc-all} is the Trotter-error induced by the finite time-step. Reducing the time-step reduces the differences observed 
between the $d$-rail simulation and the exact evolution. A more detailed discussion
on this error is made in section (see section \ref{sec:TrotterError} and appendix \ref{app:trotter-qumode}) using 
$\langle H_{\rm e}(t) \rangle$ as an indicator of numerical errors.  
We see in Fig. \ref{fig:meanfluc-all} that, for the considered time-step, the differences with respect to the exact evolution are relatively small and can 
be reduced at will by reducing $\Delta t$.

\subsubsection{Deterministic nature of the $d$-rail approach}

An important aspect of the LMG formulation, as we will see later for other techniques, is that it only requires deterministic gates between the modes that, provided that the experimental platform 
is working perfectly, are realized with 100 \% probability. This encoding is therefore attractive. However, such encoding is possible here because we used the most compact solution of the LMG model 
using at most the symmetries of the problem. Then, the problem itself becomes easy to solve on a classical computer and no quantum 
advantage is expected in this limit. Nevertheless, this approach is clearly the most direct one and is certainly the one to perform 
for early proof-of-principle applications.

\subsection{dual-rail simulation of the LMG model}

The dual-rail encoding is a specific case of $d$-rail for $d=2$, and 
as highlighted in section \ref{sec:quantumoptic}, it naturally leads to DV programming using qubits. Some experimental setups 
are already available and can provide universal platforms for
digital simulations \cite{Maring2024}. The possibility to treat 
the LMG model using digital programming is already well known (see, for instance, \cite{Cervia21,Romero22}), and we only briefly recall the few necessary ingredients to perform such calculations.  Similarly to the $d$-rail case, one can eventually use a compact representation of the $| S, S_z \rangle$ basis. This was, for instance, used in Ref. \cite{Hlatshwayo22,Hlatshwayo23} to reduce the number of qubits required for the simulation. However, this also leads to a very dense Hamiltonian requiring many more operations. Here, 
we consider the usual SU(2) encoding starting from the expression given in Eq. (\ref{eq:HPauli}), which for $N=2$ is a special case of the anisotropic XY Hamiltonian studied in Ref. \cite{Barz2015}. In this case, $N$ qubits are necessary for 
$N$ particles in the LMG model. In the dual-rail, this therefore implies $N$ photons and $2N$ optical modes since each logical 
qubit uses 2 modes. 

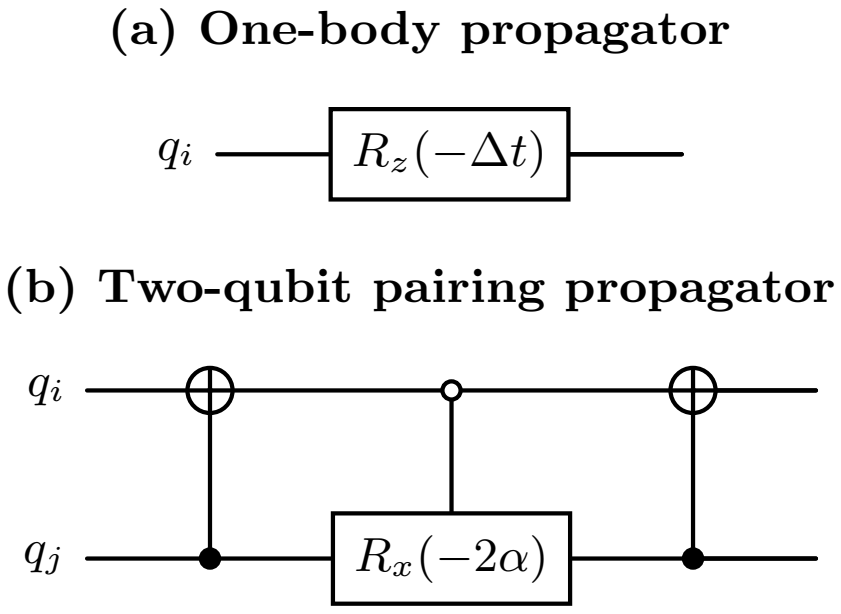
\begin{figure}
    \centering
\centering
\textbf{(a) One-body propagator}\par\medskip
\begin{quantikz}[column sep=0.75cm]
\lstick{$q_i$} & \gate{R_z(-\Delta t)} & \qw
\end{quantikz}

\vspace{0.3cm}
\textbf{(b) Two-qubit pairing propagator}\par\medskip
\begin{quantikz}[
    row sep=0.65cm,
    column sep=0.65cm
]
\lstick{$q_i$}
 & \targ{}
 & \ctrl[open]{1}
 & \targ{}
 & \qw \\
\lstick{$q_j$}
 & \ctrl{-1}
 & \gate{R_x(-2\alpha)}
 & \ctrl{-1}
 & \qw
\end{quantikz}
    \caption{Implementation of the one-qubit gate $U_i(t) = e^{i \Delta t Z_i/2}$ (panel (a)), 
    and the two-qubit gate  
$U_{ij}(\Delta t)=
\exp[i\chi\Delta t(X_iX_j-Y_iY_j)/2(N-1)]$,
where $\alpha=\chi\Delta t/(N-1)$ is used in qubit simulations for the Trotter evolution given in Eq. (\ref{eq:prop-digital}).  }
\label{fig:LMG-digital} 
\end{figure}

Using again the first-order Trotter-Suzuki decomposition of the propagator, for one time step, we write: 
\begin{eqnarray}
    U(\Delta t) &\simeq& \prod^N_{i=1} e^{i \Delta t Z_i/2} \nonumber \\
    & \times & \prod_{i<j}  \exp\!\left[ i\frac{\chi\Delta t}{2(N-1)}(X_iX_j-Y_iY_j) \right]. \label{eq:prop-digital}
\end{eqnarray}
Each of the terms can be implemented using standard qubit operations \cite{Ayral2023} shown in Fig. \ref{fig:LMG-digital}. 
We show in Fig. \ref{fig:meanfluc-all} the result of a simulation with qubits using this decomposition, again using the Trotter-Suzuki evolution with a given time-step $\Delta t$. We use the same initial state, which corresponds to each qubit being initialized in its $| 0 \rangle$ state.  
We see, in particular, that for the same time step, the digital simulation achieves slightly better energy conservation than other techniques. This can be seen more clearly later in Fig. \ref{fig:Emaxmean}.

Photonic machines based on dual-rail programming can be considered as universal digital quantum computers, since any operation can be realized a priori on these machines \cite{Knill2001,Maring2024,Couteau2025,Romera2026}. However, some of the operations can only be performed 
with a certain success probability. As we saw in the $d$-rail case, unitary operations acting on the different modes on which a single photon decomposes are deterministic. The one-body propagator shown in Fig. \ref{fig:LMG-digital}-a acts on a single photon. using the notation $(a^\dagger_{i,0} , a^\dagger_{i,1})$ for the two qumodes associated to the photon $i$, the $Z_i$ 
operator can be written as $Z_i = 2 a^\dagger_{i,0}a_{i,0}-1$. We then have:
\begin{eqnarray}
    U_i(\Delta t) &=& e^{-i \Delta t/2} e^{i \Delta t ~a^\dagger_{i,0}a_{i,0}} \nonumber 
\end{eqnarray}We recognize here the PS operation given in
Eq.~(\ref{eq:PS}). Therefore, up to a physically
irrelevant global phase, the operation can be
implemented by a phase shifter $PS_{i,0}(+\Delta t)$
acting on rail 0, or equivalently by a phase shifter
$PS_{i,1}(-\Delta t)$ acting on rail 1.
This operation is deterministic.

The two-qubit propagator is considerably more
challenging to implement experimentally, since it
requires an entangling operation between two
distinct photons. Let us consider the two-qubit operation shown in Fig. \ref{fig:LMG-digital}-b. Such operations require  
$3$ CNOT gates. Such CNOT gates unfortunately cannot be realized on photonic devices with 100 \% probability. 
One possible approach is to use heralded
controlled-NOT gates, as demonstrated experimentally in Ref.~\cite{Zeuner2018}. This technique uses two
ancillary photons prepared in an entangled state
and achieves an ideal success probability
$p_{\rm CNOT}=1/4$ for each CNOT operation. Accordingly, the probability to realize $n_{\rm step}$ Trotter time-steps for a system with $N$
particles is 
\begin{eqnarray}
   P (n_{\rm step}) &\simeq& 
    \left(\frac{1}{64}\right)^{n_{\rm step}N(N-1)/2},
\end{eqnarray}
and would require $3N(N-1)$ ancillary photons per step. 
This prevents practical simulations using the dual-rail technique unless increasing the probability of an elementary CNOT gate significantly.

\subsection{qumode simulation of the LMG model}
\label{sec:qumode}

The bosonic interpretation of the LMG model provides a natural way to encode it using qumodes. Then, the problem is equivalent to a two-interacting-qumode problem described by the Hamiltonian (\ref{eq:Hboson}), 
with the correspondence between the spin and qumode operators summarized in Eq. (\ref{eq:spin2qumode}).
In the following, we denote by $n_0 = a^\dagger_0a_0$ and $n_1= a^\dagger_1a_1$ the operators counting the number of quanta in each mode, and by $| n_1,n_0 \rangle$ the corresponding 
computational basis. Here, $\{n_i\}_{i=0,1}$ can a priori take any value between $0$ and infinity. It leads to a non-truncated Hilbert space that is the basis for the CV programming \cite{Romero2025}. The initial state considered previously corresponds to $| 0, N \rangle$. The exact evolution preserves the total number of quanta, i.e., $n_0+n_1 = N$. The situation is similar to the Bose-Hubbard model considered in Ref. \cite{Yalouz2021} for the two-site problem, although the Hamiltonian is different.     

\subsubsection{Trotter-Suzuki evolution with qumodes}

Following our previous strategy, we aim to perform 
the evolution using the first-order Trotter-Suzuki decomposition for the propagator. Starting from the correspondence between spins and qumode operators given by Eq. (\ref{eq:spin2qumode}), we can deduce 
a set of interesting relationships. Due to the relationship $S_z = (N - 2n_1)/2 = (2n_0 - N)/2$, starting from the expression (\ref{eq:PS}), we see that we have 
\begin{eqnarray}
    PS_0(\varphi) = e^{i \varphi N/2} e^{+i \varphi S_z}, ~~ PS_1(\varphi) = e^{i \varphi N/2} e^{-i \varphi S_z}.
\end{eqnarray}
Accordingly, $PS_0$ or $PS_1$, or a product of them, can be used to simulate the evolution due to the one-body term of the Hamiltonian. 
In a similar way, we can see that the Beam-Splitter can be rewritten as \cite{Yurke1986}:
\begin{eqnarray}
BS_{01}(\theta) &=& \exp\left(-2i\theta S_y\right).
\end{eqnarray}
Note that, since there are only two modes here, we will use simply $BS_{01} (\theta) = BS (\theta)$ for compactness.  

From these expressions, it is clear that using only PS and BS allows one to simulate Hamiltonians that are linear in the total spin components. Non-linearities can be simulated by using Kerr operators given by:
\begin{eqnarray}
K_j(\alpha) &=& \exp\left[ i\alpha n_j^2 \right]. 
\label{eq:kerr}
\end{eqnarray}
We have for instance: 
\begin{eqnarray}
    K_0(\alpha) &=& \exp\left[ i\alpha N^2/4 \right]
    \exp\left[i\alpha NS_z \right] \exp\left[ i\alpha S^2_z\right]. 
\end{eqnarray}
Leaving appart the irrelevant phase, using a $PS_0$ operation to absorb the linear term, we see that 
the Kerr operator $K_0$, or equivalently $K_1$ can
be used to implement the operation $e^{i \alpha S^2_z}$. 
We can finally use 
\begin{eqnarray}
BS\left(-\frac{\pi}{4}\right) \exp\left(i\alpha S_z^2\right)
BS\left(\frac{\pi}{4}\right) &=& \exp\left(i\alpha S_x^2\right).
\label{eq:rotated_Kerr}
\end{eqnarray}
to simulate a term $e^{i \alpha S^2_x}$, using a rotation analogous to those used to transform one-axis twisting into two-axis twisting in atomic spin systems \cite{Liu2011}. 

\begin{figure}
    \centering
    \begin{quantikz}[
        row sep=0.50cm,
        column sep=0.20cm
    ]
    \lstick{\text{$a_0$ }}
    & \gate[2,style={fill=bscolor}]
        {BS(\frac{\pi}{4})}
    & \gate[style={fill=Kerrcolor}]
        {K_0(\alpha_x)}
    & \gate[2,style={fill=bscolor}]
        {BS(-\frac{\pi}{4})}
    & \gate[style={fill=Kerrcolor}]
        {K_0(\alpha_z)}
    & \qw
    & \rstick{}\qw
    \\
    \lstick{\text{$a_1$ }}
    & \qw
    & \gate[style={fill=Kerrcolor}]
        {K_1(\alpha_x)}
    & \qw
    & \gate[style={fill=Kerrcolor}]
        {K_1(\alpha_z)}
    & \gate[style={fill=pscolor}]
        {PS_1(\phi_z)}
    & \rstick{}\qw
    \end{quantikz}
    \caption{Illustration of the set of operations to be performed on the two qumodes for one time step to simulate the system's evolution. }
    \label{fig:circuit-qumode}
\end{figure}
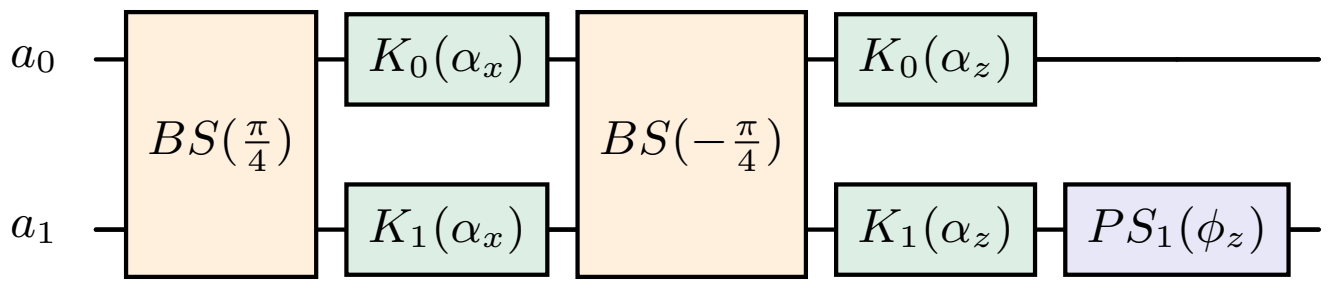

With this, we have all the required ingredients 
to perform the evolution using the CV programming. Indeed, starting from the Hamiltonian (\ref{eq:Hspin}), standard spin manipulation leads to 
\begin{eqnarray}
\frac{H_B}{\varepsilon} =\frac{\chi}{N-1}{\bf S}^2 - S_z -\frac{2\chi}{(N-1)} S^2_x - \frac{\chi}{(N-1)} S^2_z.  \label{eq:spin-xy} 
\end{eqnarray}
We disregard the $S^2$ that leads to a global phase during the evolution. For small time step $\Delta t$, we assume: 
\begin{eqnarray}
        U(\Delta t) 
        &\simeq& \exp\left(i \Delta t\,S_z\right) \nonumber \\
        &\times& \exp\left(+i \frac{\chi}{(N-1)} \Delta t\,S_z^2\right)
        \nonumber \\
        &\times& \exp\left(+i \frac{2\chi}{(N-1)} \Delta t\,S_x^2\right), \nonumber \\
        &\equiv& U_z (\Delta t)  ~ U_{zz} (\Delta t)   ~U_{xx }(\Delta t) .
\end{eqnarray}
Using the discussion above, each term of the propagator can be simulated using the following sequence:
\begin{eqnarray}
    U_z(\Delta t) &=& PS_1(\phi_z), \label{eq:sec-uz} \\
    U_{zz}(\Delta t) &=&  K_1(\alpha_z)K_0(\alpha_z ), \label{eq:sec-uzz}  \\
    U_{xx} ( \Delta t) &=& BS\left(-\frac{\pi}{4}\right) K_1(\alpha_x)K_0(\alpha_x)
BS\left(\frac{\pi}{4}\right), \label{eq:sec-uxx} 
\end{eqnarray}
with the parameters:
\begin{eqnarray}
    \left\{
    \begin{array}{l}
        \displaystyle \phi_z =  -\Delta t, \nonumber \\
        \displaystyle \alpha_z =  \frac{\chi}{2(N-1)} \Delta t, 
        \nonumber \\
        \displaystyle \alpha_x =  \frac{\chi}{(N-1)} \Delta t   .  
    \nonumber
    \end{array}
    \right. 
\end{eqnarray}
We show in Fig. \ref{fig:circuit-qumode}, the circuit corresponding to one time step. Note that 
this circuit is not unique. We used here, for instance, a symmetric form $K_0 K_1$ for $U_{zz}$ to 
avoid the use of a compensating term required if we only use $K_0$ or $K_1$. However, as we will discuss later, Kerr operations are harder to perform
compared to PS.

To complete the analyses, we mention that the expectation values of the Hamiltonian given in Eq. (\ref{eq:spin-xy}) can be obtained from those of $S_z$, $S^2_{z}$ and 
$S^2_{x}$ separately. The two former operators' values can be directly obtained by counting photons in the original basis. For the last observable, using the same 
technique as the one in (\ref{eq:rotated_Kerr}), one can perform a $BS(-\pi/4)$ prior
to the photon measurements. 

We also show in Fig. \ref{fig:meanfluc-all} results obtained using the CV programming and compare them with the exact or approximate DV simulations.

\subsubsection{Discussion on the CV method implementation}

We identified at least two critical issues with the simulation protocol we designed for the CV programming based on qumodes: (i) the preparation of the initial state, here $| 0, N \rangle$, and 
(ii) the necessity to use non-linear terms such as nonlinear Kerr operators. Most 
of the current experimental platforms work in the so-called hard-core boson limit (with a maximum of one boson per mode), and perform linear operations only. Noteworthy, 
if the platform uses the hard-core boson approximation in the input photons, one can consider $N$ photons in input, all set to $1$, and realize the operation:
\begin{eqnarray}
    | 1, 1, \cdots, 1 \rangle_N & \rightarrow& |0,N\rangle \otimes | 0, \cdots, 0 \rangle_{N-2} , \label{eq:branching}    
\end{eqnarray}
by successive application of BS. This could be achieved, for instance, for two photons using:
\begin{eqnarray}
    BS\left( \frac{\pi}{4}\right) |1,1 \rangle &=& \frac{1}{\sqrt{2}} (\ket{2,0} - \ket{0,2}),
\end{eqnarray}
due to Hong-Ou-Mandel interference \cite{Hong1987}, the output state $|0,2\rangle$ occurs with probability $1/2$. With more 
photons, one can use a set of BS iteratively so that one of the components of the final 
state is identified with the right-hand side of Eq. (\ref{eq:branching}). 
Then, the specific channel can be post-selected by measuring the $N-2$ last photon. 
However, the amplitude of these components will rapidly tend to zero. Indeed, using an ideal $ N$-mode passive interferometer with uniform coupled output gives the probability to realize (\ref{eq:branching}) equal to $P_{N \rightarrow 2} = N!/N^N \simeq\sqrt{2\pi N}\,e^{-N}$, where the last expression holds at large $N$ \cite{Spagnolo2013}.  Another possible technique would be to squeeze the photons and perform post-selection via measurement, as was recently done in Ref. \cite{Yu2026}. 

Realizing the non-linear Kerr operator in photonic devices remains a hard problem and is the subject of intensive research today. Possible methods to perform the non-linear Kerr effect have been proposed and sometimes tested experimentally. Some of them are probabilistic and use measurement non-linearity induced by measurements \cite{Costanzo2017}. Such 
probabilistic approaches might face the same difficulty that we already 
discussed in the dual-rail, i.e. that the long-time propagation 
might have a very small, almost zero probability of being realized. Other techniques have recently been shown to potentially allow deterministic realization of non-linear operators. This is the case of non-linear coupling induced by interaction with quantum dots \cite{Nielsen2025}. In recent years, optical Kerr gates have been integrated for the first time into the Clavina photonic platform \cite{Yu2026} using photon addition and subtraction, opening new perspectives.

\subsection{Trotter error analysis of the different encoding methods}
\label{sec:TrotterError}

The three encoding methods we discussed here differ significantly from one another in the number of photons, optical modes, or operations to perform at each time step. Some of them can be realized deterministically using only BS and PS, as in the case of $d$-rail encoding, while others are more challenging today due to their probabilistic nature 
or to the need for nonlinear operations. Certainly, the $d$-rail method seems most direct for today's applications. 

\begin{figure}
    \centering
    \includegraphics[width=\columnwidth]{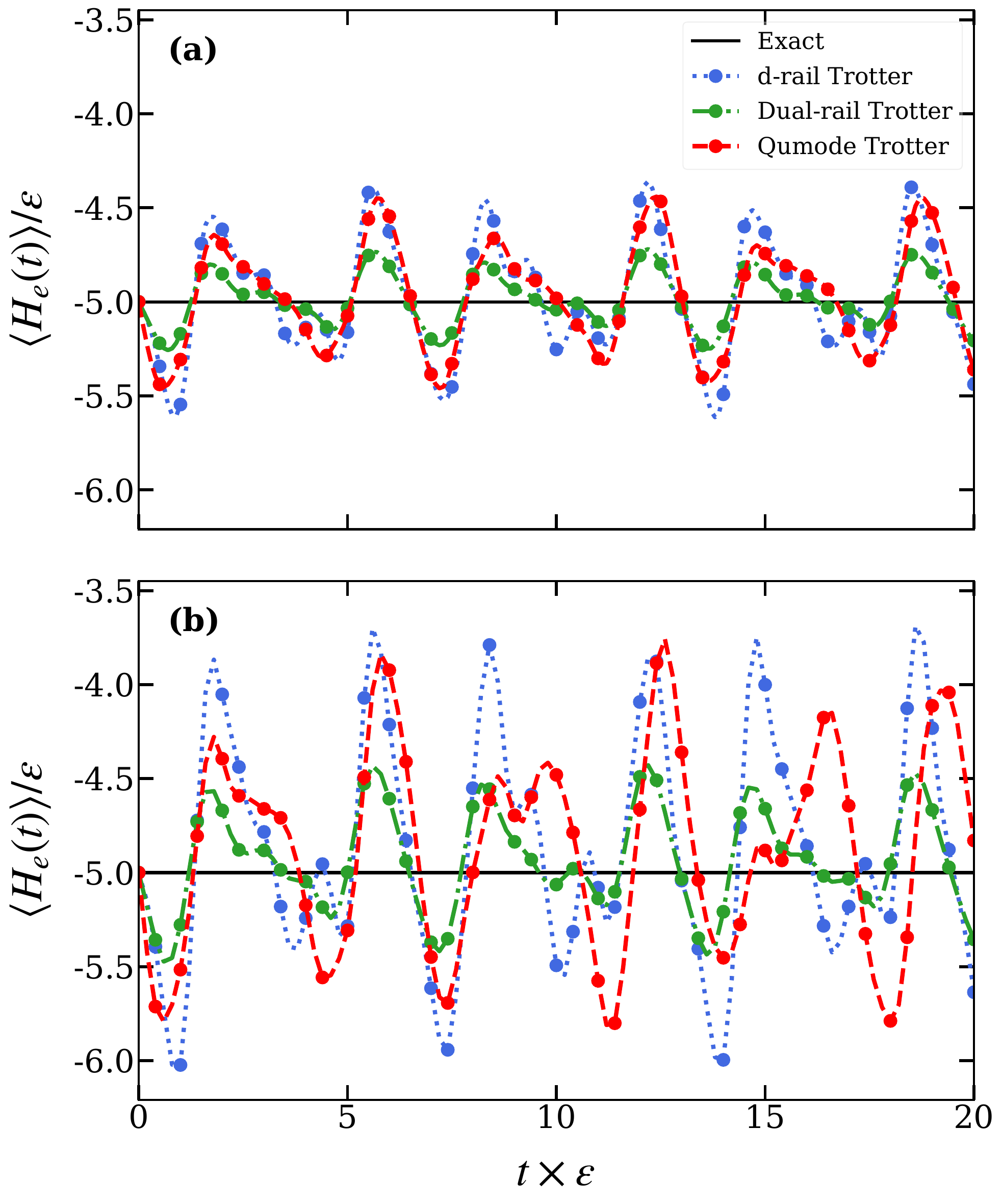}
    \caption{Evolution of the expectation value of the Hamiltonian as a function of time obtained with the three encoding methods 
    using the first-order Trotter-Suzuki approximation. We show in panels (a) and (b) results obtained using $\Delta t = 0.1$ and $0.2$ (in $\varepsilon^{-1}$ units). Other simulation parameters are the same as in Fig. \ref{fig:meanfluc-all}. In each panel, the black line indicates the exact energy, which is constant in time in the exact solution.  }
    \label{fig:Htime}
\end{figure}

The additional discussion we would like to make here concentrates on Fig. \ref{fig:meanfluc-all} on the error induced by the Trotter-Suzuki expansion. To quantify this error, we show in Figure \ref{fig:Htime} the evolution of the expectation value of the Hamiltonian as 
a function of time. Deviations from these energies can be directly traced back to the deviations observed in Fig. \ref{fig:meanfluc-all} that are expected to increase as $\Delta t$ increases. This is indeed what is observed in Fig. \ref{fig:Htime}, when increasing 
$\Delta t$ from $0.1 \varepsilon^{-1}$ to $0.2 \varepsilon^{-1}$

\begin{figure}
    \centering
    \includegraphics[width=\columnwidth]{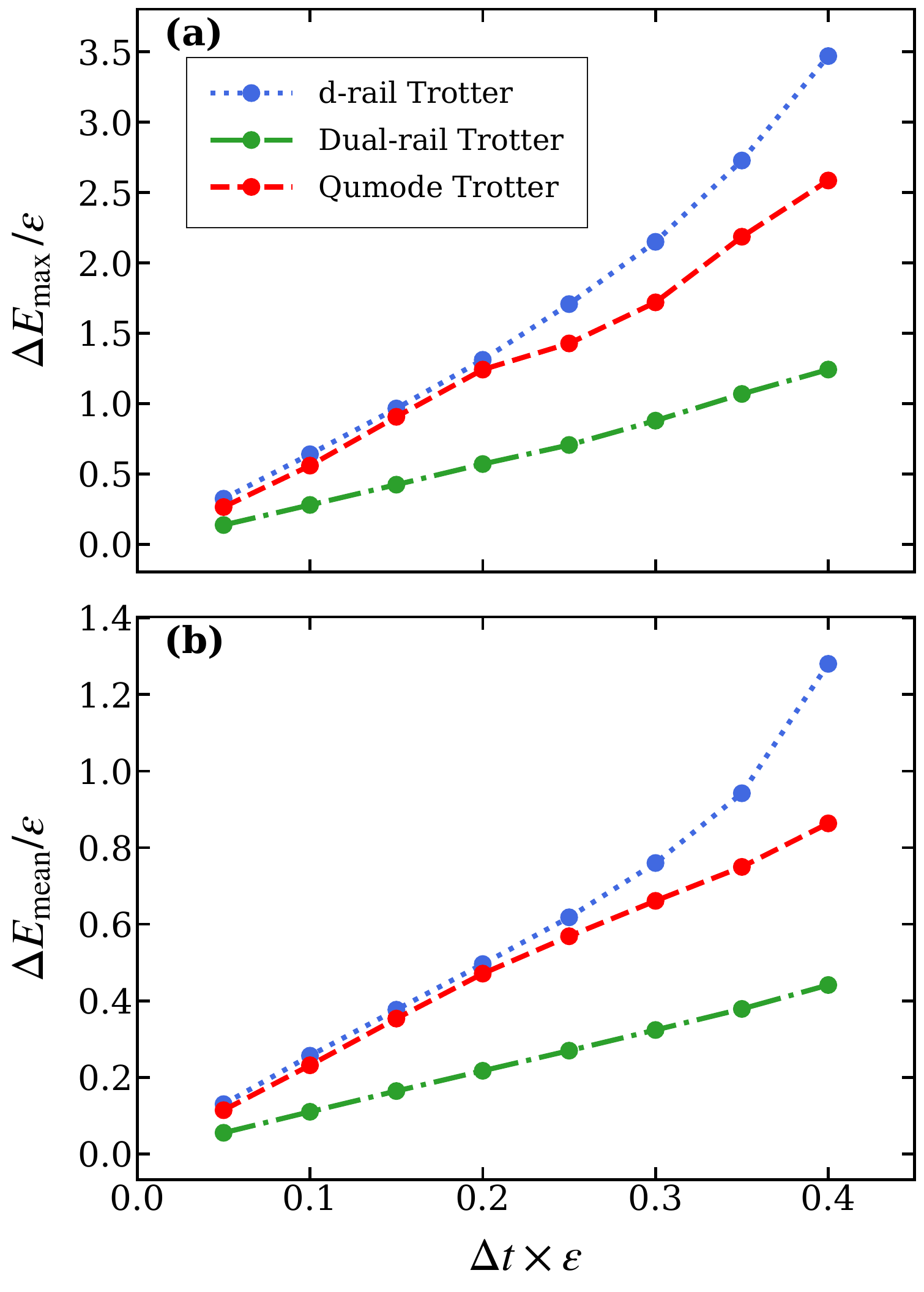}
    \caption{Evolution of (a) $\Delta E_{\rm max}$ and 
    (b) $\Delta E_{\rm mean}$ given by Eqs. (\ref{eq:DEmax}) and (\ref{eq:DEmean})  respectively, as a function of the time-step $\Delta t$ for the dual-rail, $d$-rail, and qumode description of the evolution. Here a system with $N=10$ particles and $\chi=2$ is considered. } 
    \label{fig:Emaxmean}
\end{figure}

We see that using finite Trotter time results in a breakdown of energy conservation, which, as expected, reduces as the time step decreases. Notably, one can follow the standard technique to determine the time step required to achieve a given accuracy. However, this technique would give the wrong impression that evolution accumulates errors over time and could lead to completely nonphysical results, whereas Fig. \ref{fig:meanfluc-all} and \ref{fig:Htime} show that the approximate evolutions continue to oscillate around the exact solution \cite{Heyl2019}. To better quantify the error, we define two indicators. Denoting by $T = N_{\rm step} \Delta t$ the maximal evolution time. We define the maximal and the average deviation as:
\begin{eqnarray}
    \Delta E_{\rm max} &=& \max_{t \in [0,T]} 
    | \widetilde{E}(t) - E_{\rm exact}|  ,  \label{eq:DEmax}
\end{eqnarray}
where $\widetilde{E}(t)$ denotes one of the approximate energies. The second indicator is 
the average deviation defined through:
\begin{eqnarray}
    \Delta E_{\rm mean} &=& \frac{1}{T} \int_0^{T} | \widetilde{E}(t) - E_{\rm exact}| dt . 
    \label{eq:DEmean}
\end{eqnarray}
We show in Fig. \ref{fig:Emaxmean} the evolution of these two quantities as a function of $\Delta t$. \

For all encoding methods, and for $\Delta t \varepsilon \le 0.2$, we observe a simple linear
increase of the deviation indicators as the time-step increases. For larger $\Delta t$ values, especially as $\Delta t \varepsilon > 0.3$, we start to see deviations from linear increase. These deviations are the precursors of more erratic evolutions observed in the approximate evolutions in all encodings, similar to what has been reported for Trotterized collective-spin dynamics \cite{Sieberer2019}. Above $0.2$, the first-order Trotter-Suzuki method cannot produce realistic evolutions. At smaller $\Delta t$, 
we see that the $d$-rail and qumode encoding are very close to each other, and 
that the dual-rail simulations outperform the others. This feature is already visible in 
Fig. \ref{fig:meanfluc-all} where the green curve (dual rail) is systematically closer to the exact solution compared to others. The differences in errors observed across the different encodings can be directly traced to the specific choices of circuits we used for the time evolution \cite{Childs2021}. For instance, in the dual-rail case, we first separate the Hamiltonian into one- and two-qubit terms but then keep the $(X_i X_j - Y_i Y_j)$ terms that we implement together using the circuit in panel (b) of Fig. \ref{fig:LMG-digital}. This is different from what was done, for instance, in the qumode case. Indeed, in Eq. (\ref{eq:spin-xy}), we first expressed the two-mode terms of the 
Hamiltonian in terms of $S^2_z$ and $S^2_x$ and then used the Trotter-Suzuki decomposition. This choice, referred to as $(S^2_x,S^2_z)$, is arbitrary. One might as well express the Hamiltonian in terms of $S^2_z$ and $S^2_y$ instead, or simply keep the original expression in terms of $S^2_x$ and $S^2_y$. The corresponding circuits are shown in the appendix \ref{app:trotter-qumode}, as 
well as a comparison of the errors obtained for the three decompositions in Fig. \ref{fig:error-qumode}. We see, for instance, in this figure that using the $(S^2_x,S^2_y)$ decomposition gives similar results as in the qumode case, at the price of increasing the number of operations (see Fig. \ref{fig:circuit-qumode-y}).   

\begin{figure*}[!htbp]

\includegraphics[width= \linewidth]{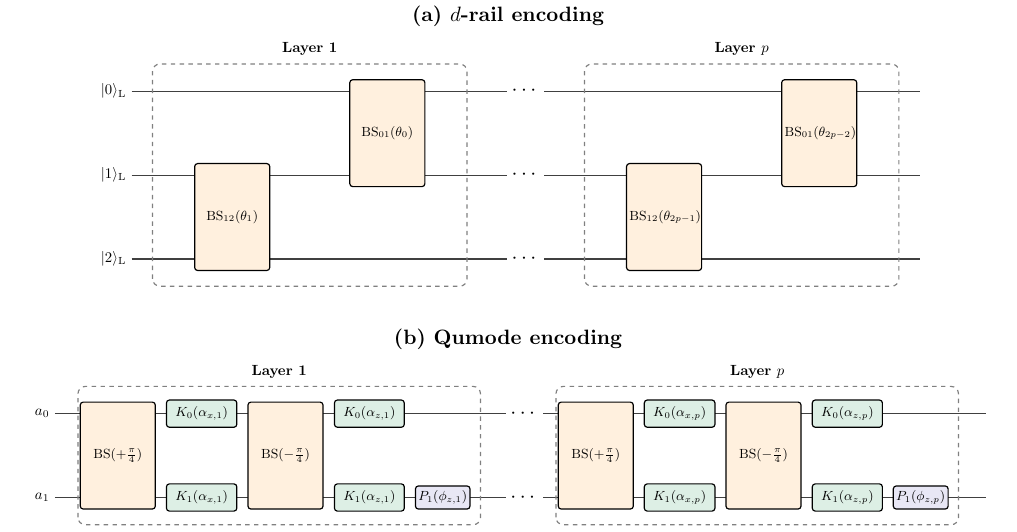}
\caption{
Variational photonic circuits for the LMG model
using (a) the $d$-rail encoding for the case $d=3$ and
(b) the qumode encoding. Both circuits consist of $p$ successive
variational layers.}
\label{vqe-circuits}
\end{figure*}

\section{Variational optimization technique}
\label{sec:vqe}
In previous sections, we investigated the real-time evolution of the LMG model using different photonic encodings. These photonic architectures can also be used
to determine the ground state of the system. Here, we illustrate this possibility using the variational quantum eigensolver (VQE) approach \cite{Peruzzo2014}.

The VQE is a hybrid quantum-classical method that approximates the ground state of a Hamiltonian by minimizing the expectation value of its energy.
This method has already been well documented, and here we briefly review the main elements relevant to this work.

Starting from a given initial state $\ket{\Psi_0}$,
we introduce a variational state of the form
\begin{equation}
    \ket{\Psi(\theta)}
    =
    U(\theta)\ket{\Psi_0},
    \label{eq:vqe-state}
\end{equation}
where $U(\theta)$ is a parameterized unitary transformation consisting of $p$ successive
variational layers,
\begin{equation}
    U(\theta)
    =
    U_p(\theta_p)
    \cdots
    U_1(\theta_1),
    \label{vqe-layers}
\end{equation}
where $\theta_\ell$ denotes the set of variational parameters associated with the $\ell$-th layer ($\ell=1,\ldots,p$).
The expectation value of the Hamiltonian is evaluated on the quantum device, and the variational parameters are optimized using
a classical optimization routine. For a given number of variational layers $p$, we define
\begin{equation}
    E_{\rm VQE}(p)
    =
    \min_{\theta}
    \bra{\Psi(\theta)}
    H
    \ket{\Psi(\theta)}.
    \label{vqe-energy}
\end{equation}
Since the LMG Hamiltonian preserves parity, the variational optimization is performed independently in the even and odd parity subspaces. The goal is then to approximate the lowest-energy eigenstate in each subspace.

\subsection{Variational circuits for the LMG model with $d$-rail and qumode encodings}

In the following, we introduce the variational
circuits for the $d$-rail and qumode encodings discussed in sections \ref{sec:drail} and \ref{sec:qumode}, respectively. The use of VQE for the LMG model using qubits is already well known \cite{Cervia21,Romero22,Chinnarasu2025}, and we
therefore do not consider the dual-rail encoding here. Single-photon VQE has been demonstrated using polarization and path encoding \cite{Lee2022} and orbital angular momentum encoding \cite{Kim2024}. Photons with orbital angular momentum have also been used to estimate excited-state energies with a subspace-search VQE \cite{Hu2026PhotonicSSVQE}.

In the $d$-rail encoding, the Lipkin model is described using a single photon distributed over $d$ optical modes. For $N=2M$ particles, we have $d=M+1$ for the even parity sector
and $d=M$ for the odd parity sector (see section \ref{sec:drail}).
To implement the $p$ variational layers introduced
in Eq. (\ref{vqe-layers}), we use the same sequence of BS operations as in Fig. \ref{fig:drail-onetimestep}, removing the PS operations. The angles associated with the BS operations are now taken as variational parameters. In each layer, the beam splitters act first on the adjacent
pairs $(m,m+1)$ with odd $m$, and then on those with even $m$. The gates within each group act on disjoint pairs and can be applied in parallel. For $d=3$, this gives $BS_{12}$ followed by $BS_{01}$, as illustrated in Fig. \ref{vqe-circuits}(a). In both parity sectors, the initial state is
$\ket{\Psi_0}=\ket{0}_{\rm L}$.

Each layer contains $d-1$ variational parameters. Accordingly, for $p$ successive layers, the
variational parameters are denoted by
$\theta_0$ to $\theta_{p(d-1)-1}$, and their
total number is given by
\begin{equation}
n  =
\begin{cases}
        pM, & \text{even parity},\\
        p(M-1), & \text{odd parity}.
    \end{cases}
    \label{vqe-parameters-drail}
\end{equation}

In the qumode encoding, the LMG model is described
by two optical modes $a_0$ and $a_1$. To implement the $p$ variational layers, we use the same sequence of operations as the one introduced for the Trotter-Suzuki evolution. The parameters associated with the Kerr and PS operations are now
taken as variational parameters, while the BS angles $\pm\pi/4$ are kept fixed. Each layer is described by the unitary
transformation
\begin{equation}
\begin{aligned}
    U_p
    ={}&
    PS_1(\phi_{z,p})
    K_1(\alpha_{z,p})
    K_0(\alpha_{z,p})
    \\
    &\times
    BS\left(-\frac{\pi}{4}\right)
    K_1(\alpha_{x,p})
    K_0(\alpha_{x,p})
    BS\left(\frac{\pi}{4}\right).
\end{aligned}
\label{vqe-qumode}
\end{equation}
The corresponding variational circuit is illustrated
in Fig. \ref{vqe-circuits}(b). Compared to the $d$-rail encoding, the number of optical modes and the number of parameters per layer do not increase with $N$.

\subsection{Convergence and results}
In order to determine the accuracy of the VQE approach for the circuits described above, we first introduce the energy error, defined as follows
\begin{equation}
    \Delta E(p)
    =
    \left|
    E_{\rm VQE}(p)-E_{\rm exact}
    \right|,
    \label{vqe-energyerror}
\end{equation}
 where $E_{\rm VQE}(p)$ is the energy obtained after VQE optimization and $E_{\rm exact}$ is the exact ground state energy obtained by the diagonalization of the LMG Hamiltonian in the corresponding parity sector. In addition, we evaluate the infidelity defined as
\begin{equation}
    1-\mathcal{F}(p)
    =
    1-\left|
    \braket{\Psi_{\rm exact}|\Psi_{\rm VQE}(p)}
    \right|^2.
    \label{eq:vqe-infidelity}
\end{equation}
An infidelity close to 0 indicates that the optimized state accurately maps the exact one.

\begin{figure}[!htbp]
    \centering
    \includegraphics[width=\columnwidth]
    {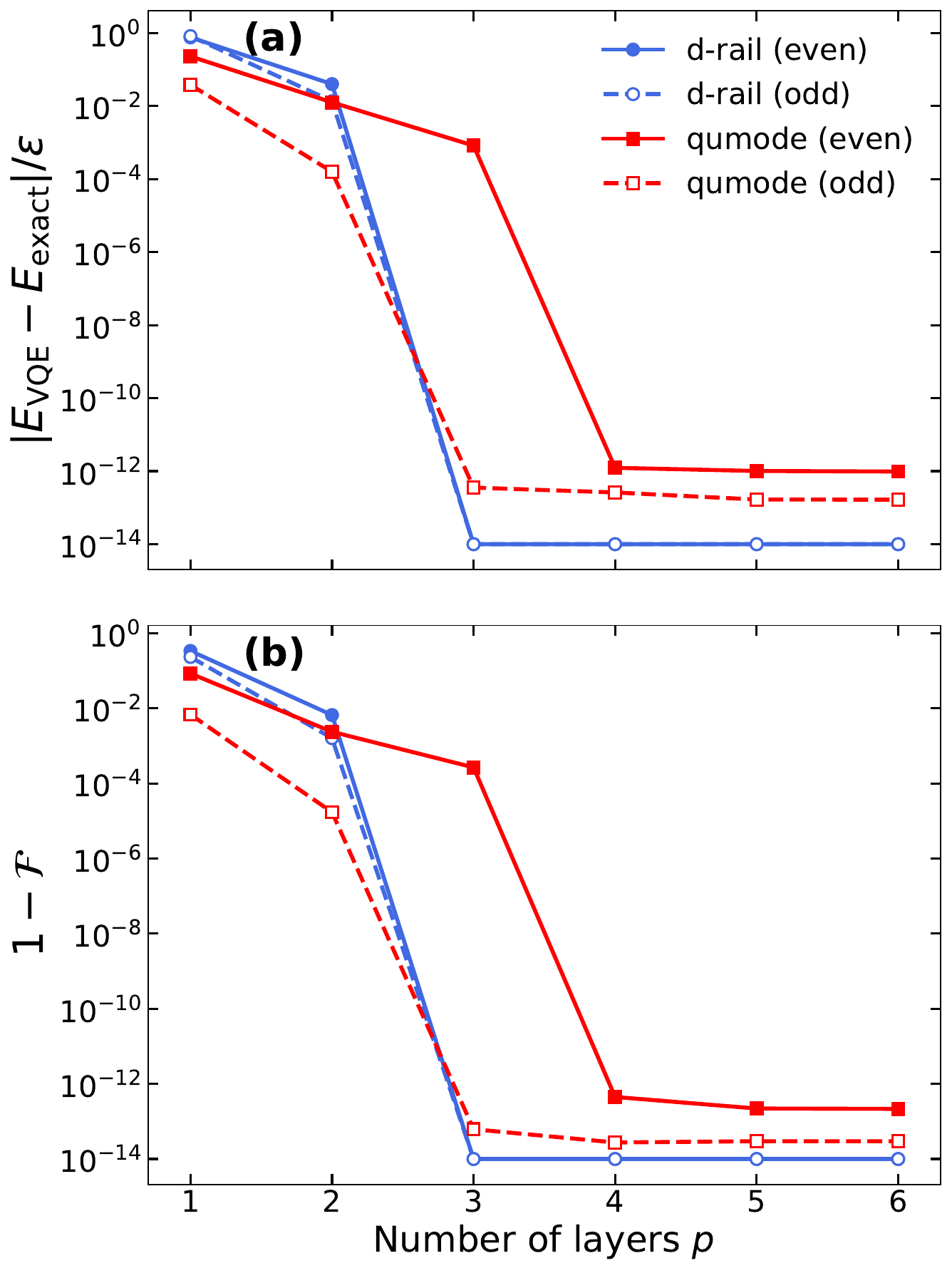}
    \caption{Convergence of the VQE approach for
    $N=10$ and $\chi=2$ using the $d$-rail (blue)
    and qumode (red) encodings. (a) Energy error
    $\Delta E(p)/\varepsilon$ and (b) infidelity
    $1-\mathcal{F}(p)$ as a function of the number
    of variational layers $p$. Solid and dashed
    lines correspond to the even and odd parities,
    respectively.}
    \label{vqe-convergence}
\end{figure}

The convergence of the VQE approach is illustrated in Fig. \ref{vqe-convergence}, where we compare the energy error and the infidelity obtained with the $d$-rail and qumode encodings. The calculations are performed for $N=10$  and $\chi=2$ by considering even and odd parities separately and a number of layers from $p=1$ to $p=6$.

As shown in Fig. \ref{vqe-convergence}(a), for a small number of layers ($p=1,2$), the qumode encoding gives smaller ground-state energy errors than the $d$-rail encoding in both parity sectors. The qumode energy error drops faster in the odd sector, reaching approximately $10^{-13}\,\varepsilon$ at $p=3$, while in the even sector it is approximately $10^{-12}\,\varepsilon$ at $p=4$. For the $d$-rail circuit with this gate order, the energy error decreases from $p=2$ to $p=3$ and achieves approximately $10^{-14}\,\varepsilon$ at $p=3$ in both parities, which corresponds to $15$ variational parameters in the even sector and $12$ in the odd sector.

It should be noted that, for $N=10$, the $d$-rail circuit uses
five variational parameters per layer in the even sector and four in the odd sector, compared with three per layer for the qumode circuit in both sectors.
The infidelity shown in Fig.\ref{vqe-convergence}(b) follows a behavior similar to that of the energy error, confirming that, at larger layer counts, the optimized variational states
reproduce the corresponding exact ground states with high precision.
We also tested a $d$-rail circuit with fixed PS of $-\pi/2$ and $+\pi/2$ around each BS and independent variational PS at the end of each layer. It achieved comparable accuracy to the circuit with BS alone, but with twice as many variational parameters per layer.

\section{Conclusions}

Here, we consider the potential of photonic quantum computers for simulating nuclear physics problems. We use the Lipkin model as a benchmark to discuss different approaches to treating this many-body problem on photonic platforms. We analyze in detail how the non-equilibrium evolution can be simulated using either a $d$-rail, dual-rail, or qumode encoding, and show that the Lipkin model can be simulated with any of these 
techniques, although they significantly differ in terms of number of photons, number of modes, and consequently, number of operations to perform. 

Guided by the operations required to simulate the evolution of the system, we also 
propose for the $d$-rail and qumode cases, specific circuits that might be used to accurately prepare the ground state of the system.  

An important aspect for future applications, both to simulate static or dynamical properties, is whether some of the operations needed to simulate a physical system can be performed deterministically or probabilistically. The former ensures that the simulation 
can be made with $100$ \% success probability, while the latter might 
induce a probability that goes to zero when the time or number of layers increases, i.e. the real evolution will have almost no chance to be simulated for very large times
or to converge to the targeted ground state. 

Such difficulties arise when performing the required CNOT operations in a dual-rail framework, or when non-linear gates, such as Kerr operators, are used in the qumode. The simulation of the Lipkin model using the $d$-rail technique is fully deterministic, which makes such encoding preferable for first  
proof-of-principle application of this model on photonic quantum processor units. 

As discussed in the introduction to the Lipkin model, this model can be either interpreted as a set of interacting bosons or fermions. This interpretation only holds when the fermions have a permutation-invariant symmetry, which allows for a significant reduction in the Hilbert space dimension on which the system can be treated.
In this limit, a classical treatment is doable even for very large particle numbers.
Here, such an assumption is also used to encode the problem on a $d$-rail or on qumodes. 
Therefore, being able to simulate the problem efficiently using the $d$-rail 
is an interesting pilot application for photonic machines, but cannot be seen 
as proof of quantum advantage over classical computing. 
Noteworthy, the dual-rail encoding does not use the permutation invariance 
symmetry. Indeed, one can relax this assumption and still use the same type of circuit to simulate the problem.  

\section{Acknowledgments} 

This project has received financial support from the CNRS through the AIQI-IN2P3 project and from the CNRS-IRN ASTRANUCAP project.  
This work is part of the HQI initiative (\href{www.hqi.fr}{www.hqi.fr}) and is supported by France 2030 under the French National Research Agency award number ``ANR-22-PNQC-0002''. We would like to thank José Miguel Arias Carrasco, Vittorio Somà, Samuel Aychet-Claisse, R\'emi Bocquet and Pedro Pérez Fernández for their support and discussions.
\appendix

\section{Hamiltonian form of the LMG model in the $d$-rail encoding}
\label{app:Hdrail}

The expression of the Hamiltonian (\ref{eq:Hspin}) in the $\{|S,S_z\rangle \}$ basis, can be obtained using the standard formulas
\begin{eqnarray}
    S_z |S,S_z\rangle &=& S_z  |S,S_z     \rangle, \nonumber \\
    S_+ |S,S_z\rangle &=& \sqrt{S(S+1) - S_z(S_z+1)}  |S,S_z + 1 \rangle , \nonumber \\
    S_- |S,S_z\rangle &=& \sqrt{S(S+1) - S_z(S_z-1)} |S,S_z - 1 \rangle.  \nonumber 
\end{eqnarray}
Using these expression in the Hamiltonian, the prescription $S=N/2$, and $S_z = N/2-k$ that corresponds to a single qudit in $d$-rail programming assigned to a given total spin $S$ block 
with both odd and even parities. The complete subspace including odd and even parity states can be described by one qudit of dimension $d=N+1$. After some straightforward manipulation, one obtains the corresponding Hamiltonian acting on 
the $d$ modes forming the photon:
\begin{eqnarray}
    H &=&  \sum_{k=0}^{N}
\left(k-\frac{N}{2}\right)a_k^\dagger a_k \nonumber \\
&+&
\sum_{k=0}^{N-2} h_k 
\left(a_{k+2}^\dagger a_k
+a_k^\dagger a_{k+2}\right),
 \quad 
 \label{eq:hk}
\end{eqnarray}
with $0\le k\le N-2$, and 
\begin{eqnarray}
    h_k =-\frac{\chi}{2(N-1)} \Lambda_k , \nonumber 
\end{eqnarray}
where we define:
\begin{eqnarray}
    \Lambda_k &=& \sqrt{(k+1)(k+2)(N-k)(N-k-1)} .
\end{eqnarray}
The number of modes and the qudit size can be eventually reduced by using
the parity symmetry of the LMG model.
Following the discussion in section \ref{sec:drail}, and considering the 
case $N=2M$, one can separate the states having even values of $k$ from those 
having odd values. Focusing first on the former case, and introducing the label 
$k=2m$, with $m=0, \cdots, M$ labeling the modes. The qudit is now associated with 
$d = M+1$ modes having the Hamiltonian:
\begin{eqnarray}
    H_{\rm e} &=&  \sum_{m=0}^{M}
\left(2m -\frac{N}{2}\right)a_m^\dagger a_m  \nonumber \\
&+& \sum_{m=0}^{M-1} h_{2m}  \left(a_{m+1}^\dagger a_m
    +a_m^\dagger a_{m+1}\right). \label{eq:hk-even} 
\end{eqnarray}
Similarly, the odd parity sector can be described by a single qudit with $d=M$
subject to the qumode Hamiltonian: 
\begin{eqnarray}
    H_{\rm o} &=&  \sum_{m=0}^{M-1}\left(2m+1 -\frac{N}{2}\right) a_m^\dagger a_m \nonumber \\
    &+& \sum_{m=0}^{M-2} h_{2m+1}  \left(a_{m+1}^\dagger a_m +a_m^\dagger a_{m+1}\right).
    \label{eq:hk-odd}
\end{eqnarray}
In the main text, we will use the compact notations 
\begin{eqnarray}
    \varepsilon^{\rm e}_m &=& 
    \left(2m -\frac{N}{2}\right) , \quad \varepsilon^{\rm o}_m = \left(2m+1 -\frac{N}{2}\right). \label{eq:ee-eo}
\end{eqnarray}

One can express the operators $S^2_x$ and $S^2_y$ similarly in the odd- or even-parity block. 
Indeed, using the spin identity:
\begin{eqnarray}
 \displaystyle S_x^2 &= \frac12\left[\mathbf S^2-S_z^2\right]
          +\frac14(S_+^2+S_-^2),\\
\displaystyle  S_y^2 &= \frac12\left[\mathbf S^2-S_z^2\right]
          -\frac14(S_+^2+S_-^2).
\end{eqnarray}
One obtains, for instance in the even block sector, the expressions:
\begin{eqnarray}
 (S_x^2)_{\rm e} &=& \sum_{m=0}^{M}D_m a_m^\dagger a_m  \nonumber \\
  &+& \frac{1}{4}\sum_{m=0}^{M-1}\Lambda_{2m} \left(a_{m+1}^\dagger a_m+a_m^\dagger a_{m+1}\right), \label{eq:sx2-drail-even}\\
 (S_y^2)_{\rm e} &=& \sum_{m=0}^{M}D_m a_m^\dagger a_m \nonumber \\
  &-& \frac{1}{4} \sum_{m=0}^{M-1}\Lambda_{2m}
  \left(a_{m+1}^\dagger a_m+a_m^\dagger a_{m+1}\right),
 \label{eq:sy2-drail-even}
\end{eqnarray}
with:
\begin{eqnarray}
    D_m &=& \frac{1}{2}
    \left[
    \frac{N}{2}\left(\frac{N}{2}+1\right)
    -\left(\varepsilon^{\rm e}_m\right)^2
    \right].
\end{eqnarray}
%\end{widetext}

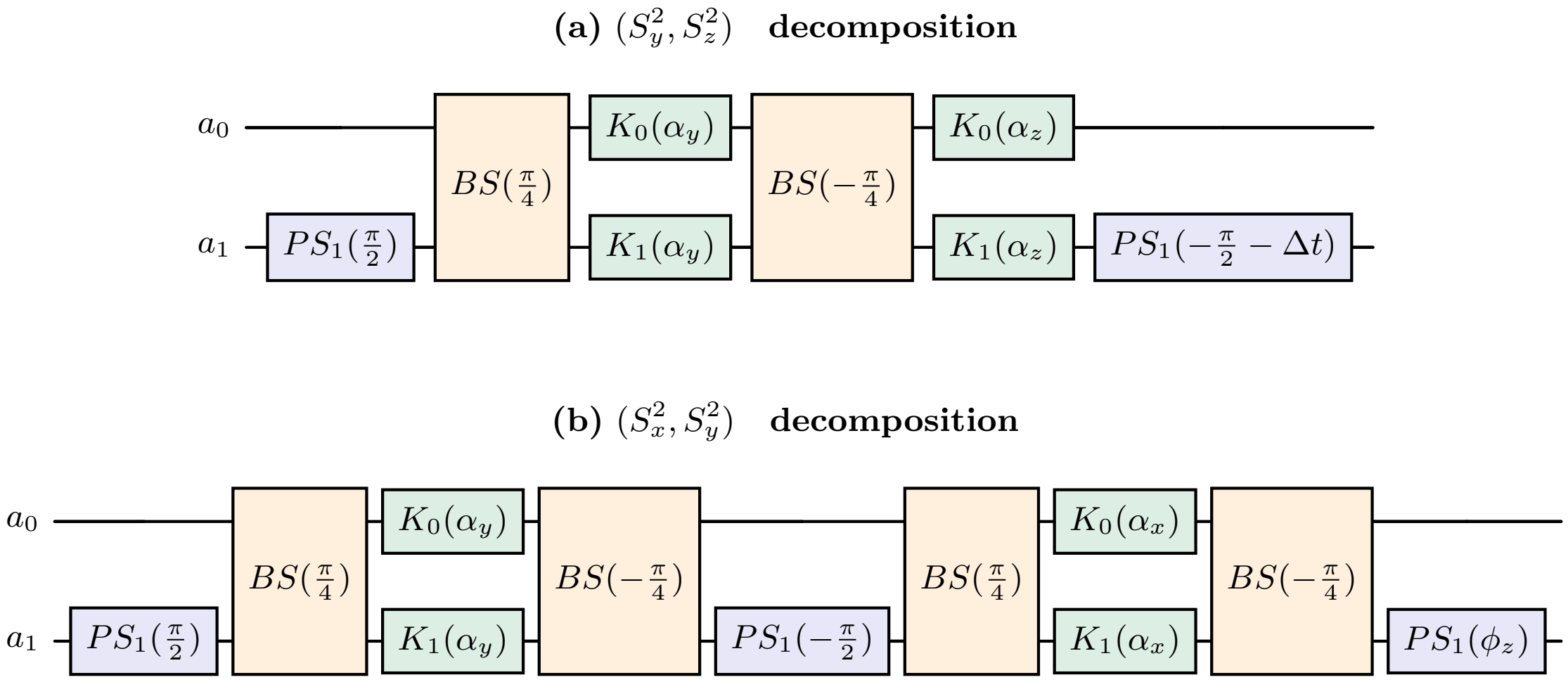
\begin{figure*}
    \centering
    {\bf (a)} $(S^2_y, S^2_z)$ ~ {\rm  \bf decomposition} \vspace*{0.3cm} \\
    \begin{quantikz}[
        row sep=0.50cm,
        column sep=0.20cm
    ]
    \lstick{\text{$a_0$}}
    & \qw
    & \gate[2,style={fill=bscolor}]
        {BS(\frac{\pi}{4})}
    & \gate[style={fill=Kerrcolor}]
        {K_0(\alpha_y)}
    & \gate[2,style={fill=bscolor}]
        {BS(-\frac{\pi}{4})}
    & \gate[style={fill=Kerrcolor}]
        {K_0(\alpha_z)}
    & \qw
    & \qw
    \\
    \lstick{\text{$a_1$}}
    & \gate[style={fill=pscolor}]
        {PS_1(\frac{\pi}{2})}
    & \qw
    & \gate[style={fill=Kerrcolor}]
        {K_1(\alpha_y)}
    & \qw
    & \gate[style={fill=Kerrcolor}]
        {K_1(\alpha_z)}
    & \gate[style={fill=pscolor}]
        {PS_1(-\frac{\pi}{2}-\Delta t)}
    & \qw
    \end{quantikz} \vspace*{1.cm} \\

    {\bf (b)} $(S^2_x, S^2_y)$ ~ {\rm \bf decomposition} \vspace*{0.3cm} \\

    \begin{quantikz}[
        row sep=0.50cm,
        column sep=0.15cm
    ]
    \lstick{$a_0$}
    & \qw
    & \gate[2,style={fill=bscolor}]
        {BS(\frac{\pi}{4})}
    & \gate[style={fill=Kerrcolor}]
        {K_0(\alpha_y)}
    & \gate[2,style={fill=bscolor}]
        {BS(-\frac{\pi}{4})}
    & \qw
    & \gate[2,style={fill=bscolor}]
        {BS(\frac{\pi}{4})}
    & \gate[style={fill=Kerrcolor}]
        {K_0(\alpha_x)}
    & \gate[2,style={fill=bscolor}]
        {BS(-\frac{\pi}{4})}
    & \qw
    & \rstick{}\qw
    \\
    \lstick{$a_1$}
    & \gate[style={fill=pscolor}]
        {PS_1(\frac{\pi}{2})}
    & \qw
    & \gate[style={fill=Kerrcolor}]
        {K_1(\alpha_y)}
    & \qw
    & \gate[style={fill=pscolor}]
        {PS_1(-\frac{\pi}{2})}
    & \qw
    & \gate[style={fill=Kerrcolor}]
        {K_1(\alpha_x)}
    & \qw
    & \gate[style={fill=pscolor}]
        {PS_1(\phi_z)}
    & \rstick{}\qw
    \end{quantikz}
    \caption{
    Alternative implementation of one Trotter step
    for the Lipkin Hamiltonian using the decomposition
     $(S_y^2,S_z^2)$ [panel (a)] or $(S_x^2,S^2_y)$ [panel (b)].
    }
    \label{fig:circuit-qumode-y}
\end{figure*}
\begin{figure}
    \centering
    \includegraphics[width=\linewidth]{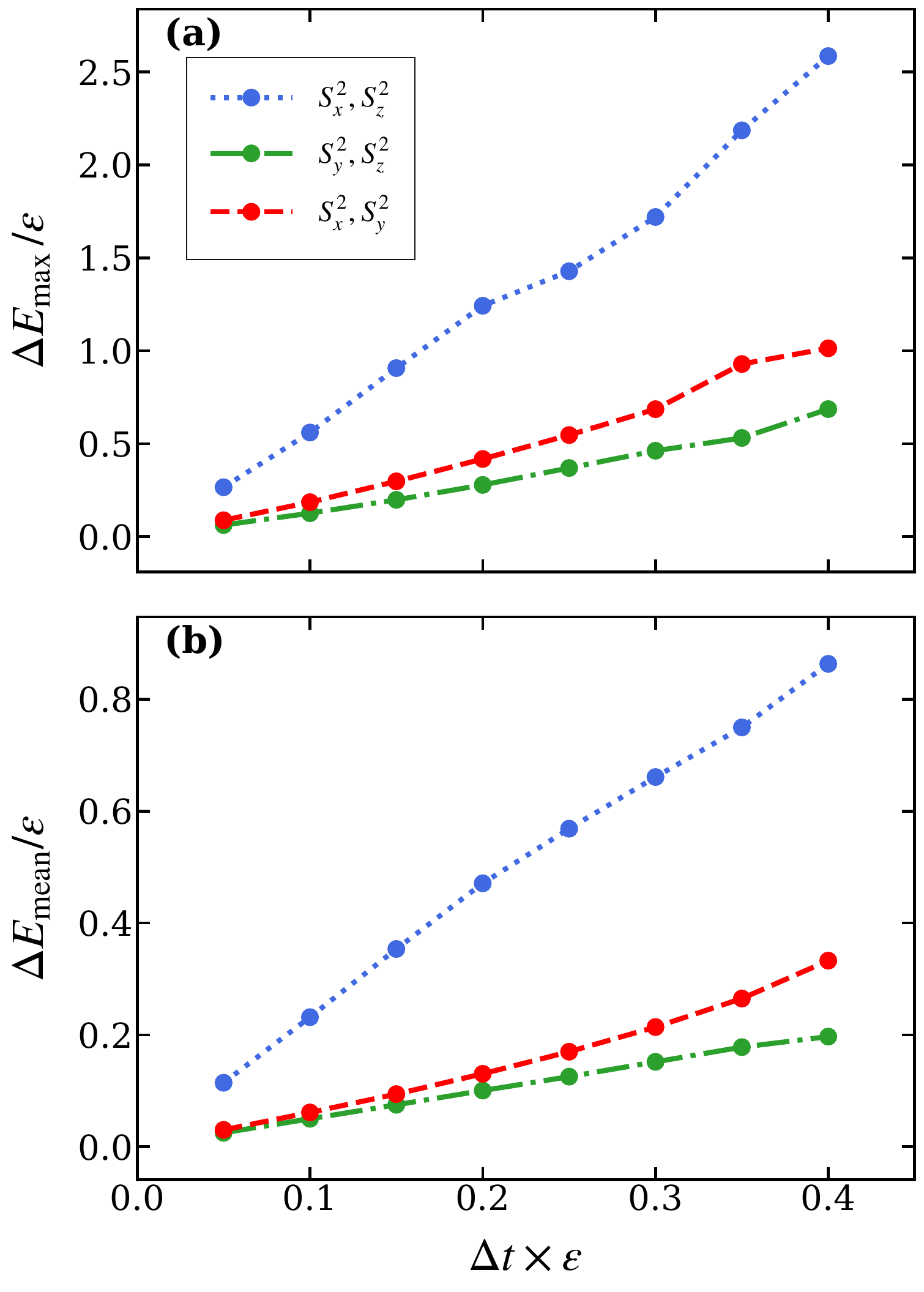}
    \caption{Same as Figure \ref{fig:Emaxmean}, where we compare the maximum and mean energy errors using the three possible decompositions of the Hamiltonian. }
    \label{fig:error-qumode}
\end{figure}

%\begin{widetext}
\section{Alternative Trotter-Suzuki evolution for the qumode formulation}
\label{app:trotter-qumode}

The implementation made in the main text 
for the qumode case consists in first re-expressing the 
Hamiltonian in terms of $S^2_x$ and $S^2_z$ and then perform the Trotter-Suzuki decomposition. This strategy and the corresponding circuits are not unique. As an alternative, one can actually instead express the Hamiltonian in terms of $S^2_z$ and $S^2_y$, or keep the original form of the Hamiltonian instead in terms of $(S^2_x - S^2_y)$ and implement $ S^2_x$ and $ S^2_y$ separately. These two options, referred as $(S^2_y,S^2_z)$ and $(S^2_x,S^2_y)$ are briefly discussed below. 

\noindent{\bf $(S^2_y,S^2_z)$ option:} This option consists in starting from the Hamiltonian given: 
\begin{eqnarray}
\frac{H_B}{\varepsilon} = -\frac{\chi}{N-1}{\bf S}^2 - S_z
+\frac{2\chi}{N-1}S_y^2
+\frac{\chi}{N-1}S_z^2.
\label{eq:spin-yz}
\end{eqnarray}
The different contributions to the propagator
can therefore be implemented through
\begin{eqnarray}
U_z(\Delta t)
&=&PS_1(\phi_z),
\label{eq:sec-uz-y}
\\
U_{zz}(\Delta t)
&=&K_1(\alpha_z)K_0(\alpha_z),
\label{eq:sec-uzz-y}
\\
U_{yy}(\Delta t)
&=&
PS_1\left(-\frac{\pi}{2}\right)
BS\left(-\frac{\pi}{4}\right)
\nonumber\\
&&\times K_1(\alpha_y)K_0(\alpha_y)
BS\left(\frac{\pi}{4}\right)
PS_1\left(\frac{\pi}{2}\right),
\label{eq:sec-uyy}
\end{eqnarray}
where global phases are omitted.
The corresponding parameters are
\begin{eqnarray}
\left\{
\begin{array}{l}
\displaystyle \phi_z=  -\Delta t,\\[2mm]
\displaystyle \alpha_z=
-\frac{\chi}{2(N-1)}\Delta t,\\[2mm]
\displaystyle \alpha_y=
-\frac{\chi}{N-1}\Delta t.
\end{array}
\right.
\label{eq:parameters-yz}
\end{eqnarray}
and the circuit is shown in panel (a) of Fig. \ref{fig:circuit-qumode-y}.

\noindent {\bf $(S^2_x,S^2_y)$ option}: In this case, we use the original form of the Hamiltonian given by Eq. (\ref{eq:Hspin}).
The first-order Trotter-Suzuki decomposition directly gives the propagator: 
\begin{eqnarray}
U(\Delta t)
&\simeq& \exp\left(+i\Delta t S_z\right) \exp\left(
+i\frac{\chi}{N-1}\Delta t S_x^2\right)
\nonumber\\
&\times& \exp\left(
-i\frac{\chi}{N-1}\Delta t S_y^2\right)
\nonumber\\
&\equiv& U_z(\Delta t)
~U_{xx}(\Delta t)
~U_{yy}(\Delta t).
\label{eq:trotter-xy}
\end{eqnarray}
Using the expressions derived previously, the different 
terms of the propagator can be implemented, up to global 
phases, using the following optical operations:
\begin{eqnarray}
U_z(\Delta t) &=& PS_1(\phi_z),\\
U_{xx}(\Delta t) &=&
BS\left(-\frac{\pi}{4}\right)
K_1(\alpha_x)K_0(\alpha_x)
BS\left(\frac{\pi}{4}\right),\\
U_{yy}(\Delta t) &=&
PS_1\left(-\frac{\pi}{2}\right)
BS\left(-\frac{\pi}{4}\right)
\nonumber\\
&&\times K_1(\alpha_y)K_0(\alpha_y)
BS\left(\frac{\pi}{4}\right)
PS_1\left(\frac{\pi}{2}\right),
\end{eqnarray}
with the parameters 
\begin{eqnarray}
\left\{
\begin{array}{l}
\displaystyle \phi_z=-\Delta t,\\[2mm]
\displaystyle \alpha_x=
+\frac{\chi}{2(N-1)}\Delta t,\\[2mm]
\displaystyle \alpha_y=
-\frac{\chi}{2(N-1)}\Delta t.
\end{array}
\right.
\label{eq:parameters-xy}
\end{eqnarray}
The corresponding circuit is shown in panel (b) of Fig. \ref{fig:circuit-qumode-y}. 

We compare in Figure \ref{fig:error-qumode} the error on the energy as a function of time using the three decomposition options. In this figure, $(S^2_x, S^2_z)$ refers to the option presented in the main text and already shown in Fig. \ref{fig:Emaxmean}. We clearly see in this figure that the choice of decomposition strongly influences the energy error during propagation. 
%\end{widetext}

\bibliographystyle{apsrev4-2}
\bibliography{bibli_photon}
%\bibliography{ibm_bosons_to_qubits_qc}

\end{document}